\documentclass[aps,pra,twocolumn,amsmath,amssymb,superscriptaddress,nofootinbib]{revtex4-2}
\usepackage[utf8]{inputenc}
\usepackage[T1]{fontenc}
\usepackage[english]{babel}
\usepackage{graphicx} \usepackage{bm}
\begin{document}
\title{Field-free molecular alignment and orientation by a single two-color triangular laser pulse}
\author{Eugene A. Koval} \email[]{e-cov@yandex.ru}
\affiliation{Bogoliubov Laboratory of Theoretical Physics, Joint Institute for Nuclear Research, Dubna, Moscow Region 141980, Russian Federation}
\date{\today}
\begin{abstract}
We calculate the field-free alignment and orientation of a polar linear molecule (HBr) driven by a single nonresonant two-color (\(\omega,2\omega\)) laser pulse with a triangular envelope at rotational temperatures from 1 to 30~K. We compare the maximum response during the pulse with the field-free dynamics after its turn-off. While the maximum during-pulse alignment saturates rapidly with increasing pulse duration, both the post-pulse alignment and orientation exhibit pronounced nonmonotonic structure across durations ranging from the impulsive to the near-adiabatic regime. At 1~K, the post-pulse alignment approaches \(0.9\) for short pulses, whereas the post-pulse orientation peaks near \(0.6\) at intermediate durations. Analysis of the time-dependent rotational-state populations shows that varying the pulse duration strongly changes the rotational wave population distribution with changing the residual field-free rotational wave-packet. For short pulses the maximum alignment monotonically grows with total intensity. 
\end{abstract}
\maketitle
\section{Introduction} \label{sec:introduction}
Laser-induced molecular alignment and orientation provide direct control over the angular distribution of gas-phase molecules, which is exploited in high-harmonic generation, photoelectron angular distribution measurements, molecular-frame imaging, and quantum information protocols~\cite{itatani2004tomographic,holmegaard2010photoelectron,karamatskos2019molecular,mun2022all} (see Refs.~\cite{koch2019quantum,nautiyal2021orientation,hong2023quantumREVIEW} for recent reviews).
In a nonresonant linearly polarized laser field, the anisotropic polarizability interaction scales as \(\cos^2\theta\), where \(\theta \) is the angle between the molecular axis and the field polarization vector. This interaction aligns the molecular axis along the polarization direction without distinguishing head from tail. Breaking head-tail symmetry in polar molecules requires an interaction odd in \(\cos\theta\). In the two-color (\(\omega,2\omega\)) scheme, mixing of the fundamental and second-harmonic fields through the molecular hyperpolarizability generates such an odd term~\cite{kanai2001numerical,tehini2008field}, enabling all-optical field-free orientation~\cite{de2009field,oda2010all,kraus2014two}.
Because peak laser intensities are bounded by strong-field ionization, temporal pulse shaping is often used to optimize rotational excitation~\cite{leibscher2003molecular,bisgaard2004observation,zhang2011controlling,ren2014alignment,tyagi2017effect}. In particular, varying the pulse duration tunes the dynamics between the impulsive regime and the adiabatic regime, where the molecule follows the instantaneous pendular eigenstates~\cite{ortigoso1999time,torres2005dynamics}. While asymmetric envelopes have been explored for terahertz orientation~\cite{arya2013field}, the behavior of two-color optical orientation under a finite-duration triangular envelope has received less attention.
A triangular pulse rises and falls linearly and vanishes identically outside a finite time interval. This allows the duration to be varied continuously at fixed peak intensity and harmonic ratio, while cleanly separating the driven response during the pulse from the field-free evolution afterward. Here, we investigate the rotational dynamics of HBr exposed to a single two-color triangular pulse over temperatures from 1 to 30~K. We examine the duration dependence of the during-pulse and post-pulse alignment and orientation, trace the underlying rotational-state populations for short, intermediate, and long pulses, and check the scaling with peak intensity and relative harmonic phase.
\section{Model and numerical method} \label{sec:model}
\subsection{Rotational Hamiltonian and two-color interaction} \label{sec:hamiltonian}
We model HBr as a rigid linear rotor in its vibronic ground state. The rotational wave function \(\psi(\theta,\phi,t)\) obeys the time-dependent Schr\"odinger equation
\begin{equation} i\hbar \frac{\partial}{\partial t}\psi(\theta,\phi,t) =\left[B\bm{J}^{2}+V(\theta,t)\right]\psi(\theta,\phi,t), \label{eq:schrodinger} \end{equation}
where \(B=\hbar^2/(2I)\) is the rotational constant, \(I\) is the moment of inertia, and \(\bm{J}\) is the dimensionless angular-momentum operator. Since both laser harmonics are linearly polarized along the same laboratory axis (\(\theta=0\)), the potential is independent of the azimuthal angle \(\phi \), and the magnetic quantum number \(M\) is conserved.
The total electric field is written as
\begin{align} E(t)={}&E_\omega(t)\cos(\omega t) +E_{2\omega}(t)\cos(2\omega t+\delta), \label{eq:field}\\ E_\omega(t)={}&E_0\gamma f(t),\qquad E_{2\omega}(t)=E_0\sqrt{1-\gamma^2}\,f(t), \label{eq:envelopes} \end{align}
where \(\delta \) is the relative phase between the harmonics and \(0\leq\gamma\leq1\) controls the peak intensity partition:
\begin{equation} I_0^{(\omega)}=\gamma^2 I_{\mathrm{tot}},\qquad I_0^{(2\omega)}=(1-\gamma^2)I_{\mathrm{tot}}, \label{eq:intensity_partition} \end{equation}
keeping \(I_{\mathrm{tot}}=I_0^{(\omega)}+I_0^{(2\omega)}\) constant. At fixed \(I_{\mathrm{tot}}\), the amplitude product \(E_\omega^2E_{2\omega}\propto \gamma^2\sqrt{1-\gamma^2}\) entering the hyperpolarizability interaction reaches its maximum at \(\gamma^2=2/3\), i.e., \begin{equation} \frac{I_0^{(\omega)}}{I_0^{(2\omega)}}=2. \label{eq:optimal_ratio} \end{equation}
We fix \(\gamma^2=2/3\) throughout our calculations.
In the dipole approximation, the molecule--field interaction is~\cite{kanai2001numerical} \begin{align} V(\theta,t)={}&-\mu_0E(t)\cos\theta \nonumber\\ &-\frac{1}{2}E^2(t) \left[\Delta\alpha\cos^2\theta+\alpha_\perp\right] \nonumber\\ &-\frac{1}{6}E^3(t) \left[\Delta\beta\cos^3\theta+3\beta_\perp\cos\theta\right], \label{eq:instantaneous_potential} \end{align}
where \(\Delta\alpha=\alpha_\parallel-\alpha_\perp\), \(\Delta\beta=\beta_\parallel-3\beta_\perp\), \(\mu _{0}\) is the permanent dipole moment, and \(\alpha _{\parallel ,\perp }\) and \(\beta _{\parallel ,\perp }\) are the parallel and perpendicular components of the static polarizability and first hyperpolarizability tensors, respectively.
For an \(800\)~nm fundamental wavelength, the optical period (\(\approx 2.67\)~fs) is three orders of magnitude shorter than the rotational period of HBr. Averaging Eq.~(\ref{eq:instantaneous_potential}) over an optical cycle eliminates the permanent-dipole coupling and yields the effective potential~\cite{kanai2001numerical,tehini2008field} \begin{align} V_{\mathrm{eff}}(\theta,t)={}& -\frac{E_\omega^2(t)+E_{2\omega}^2(t)}{4} \left[\Delta\alpha\cos^2\theta+\alpha_\perp\right] \nonumber\\ &-\frac{E_\omega^2(t)E_{2\omega}(t)}{8}\cos\delta \left[\Delta\beta\cos^3\theta+3\beta_\perp\cos\theta\right]. \label{eq:effective_potential} \end{align}
The first term drives alignment via \(\cos^2\theta\), whereas the second term introduces odd powers of \(\cos\theta\) and governs the degree and direction of orientation through \(\cos\delta\).
\subsection{Triangular envelope} \label{sec:envelope}
Both harmonics share the symmetric triangular envelope
\begin{equation} f(t)= \begin{cases} 1-\vert{}t\vert{}/\tau, & \vert{}t\vert{}<\tau,\\ 0, & \vert{}t\vert{}\geq\tau, \end{cases} \label{eq:triangular_envelope} \end{equation}
where \(\tau \) is the full width at half maximum (FWHM) of the field-amplitude envelope \(f(t)\).
\subsection{Observables and numerical parameters} \label{sec:observables}
The instantaneous alignment and orientation are quantified by the expectation values
\begin{equation} \left\langle\cos^k\theta\right\rangle =\int_0^{2\pi}\!\!\int_0^\pi \cos^k\theta\,\vert{}\psi(\theta,\phi,t)\vert{}^2 \sin\theta\,\mathrm{d}\theta\,\mathrm{d}\phi, \qquad k=1,2, \label{eq:observables} \end{equation}
with \(\langle\cos^2\theta\rangle=1/3\) and \(\langle\cos\theta\rangle=0\) for an isotropic sample. At rotational temperature \(T\), thermal averaging over an initial Boltzmann distribution gives
\begin{equation} \left\langle\cos^k\theta\right\rangle_T =\frac{1}{Z}\sum_{J=0}^{\infty}\sum_{M=-J}^{J} e^{-E_J/(k_BT)} \left\langle\psi_{JM}(t)\right\vert{}\cos^k\theta \left\vert{}\psi_{JM}(t)\right\rangle, \label{eq:thermal_average} \end{equation} where \begin{equation} Z=\sum_{J=0}^{\infty}(2J+1)e^{-E_J/(k_BT)},\qquad E_J=BJ(J+1), \label{eq:partition_function} \end{equation}
and \(\vert{}\psi_{JM}(t)\rangle\) denotes the state evolved from the field-free eigenstate \(\vert{}J,M\rangle\)~\cite{machholm2001postpulse,tehini2012field}. We track the maxima of \(\langle\cos^2\theta\rangle_T\) and \(\vert{}\langle\cos\theta\rangle_T\vert{}\) separately inside the pulse support (\(0<t<2\tau\)) and in the field-free region (\(t\geq 2\tau\)).
We integrate Eq.~(\ref{eq:schrodinger}) with the cycle-averaged potential \(V_{\mathrm{eff}}(\theta,t)\) using a second-order split-operator method~\cite{marchuk1990splitting}. The molecular parameters of HBr are \(\mu_0=0.828\)~D, \(\widetilde{B}=B/(hc)=8.3482\text{ cm}^{-1}\) (rotational period \(T_{\mathrm{rot}}=1/(2c\widetilde{B})\simeq 1.998\)~ps), \(\alpha_\parallel=3.64\text{ \AA}^3\), \(\alpha_\perp=3.315\text{ \AA}^3\), \(\beta_\parallel=-1.07\times 10^9\text{ \AA}^5\), and \(\beta_\perp=4.3\times 10^8\text{ \AA}^5\)~\cite{bishop1999effects,pinkham2008extracting}. Unless noted otherwise, we set \(I_{\mathrm{tot}}=7\times 10^{13}\text{ W/cm}^2\) and \(\delta=0\). We neglect strong-field ionization depletion in order to isolate the rotational dynamics across the full range of pulse durations.
\section{Results and discussion} \label{sec:results}
\subsection{Dependence on pulse duration and temperature} \label{sec:duration}
\begin{figure}[t]
\centering
\includegraphics[width=\columnwidth]{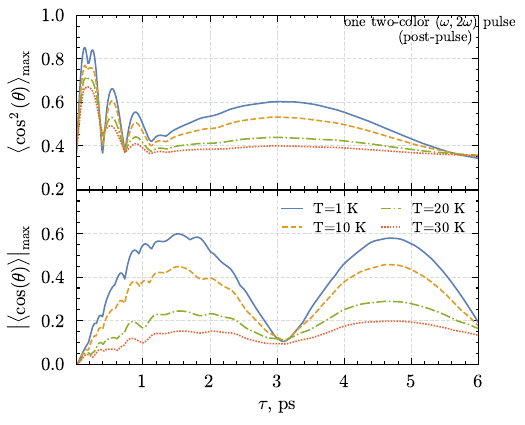}
\caption{Maximum post-pulse alignment \(\langle\cos^2\theta\rangle_{\max}\) (upper panel) and orientation \(\vert{}\langle\cos\theta\rangle\vert{}_{\max}\) (lower panel) versus the triangular-envelope duration \(\tau \) at \(I_{\mathrm{tot}}=7\times 10^{13}\text{ W/cm}^2\). Solid, dashed, dash-dotted, and dotted curves correspond to \(T=1\), 10, 20, and 30~K, respectively.} \label{fig:duration_postpulse} \end{figure}
\begin{figure}[t]
\centering
\includegraphics[width=\columnwidth]{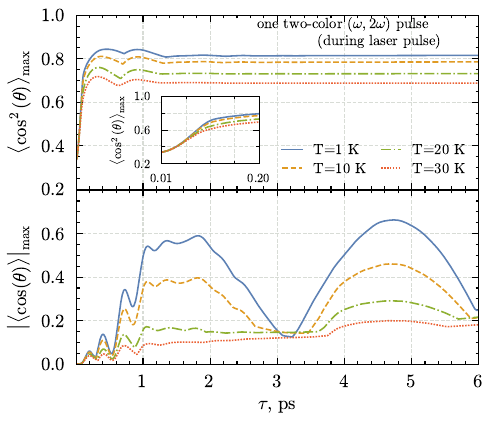}
\caption{Maximum during-pulse alignment (upper panel) and orientation (lower panel) for the same parameters and line styles as in Fig.~\ref{fig:duration_postpulse}. The inset magnifies the short-duration region.}
\label{fig:duration_duringpulse} \end{figure}
Figures~\ref{fig:duration_postpulse} and~\ref{fig:duration_duringpulse} contrast the post-pulse and during-pulse maxima as functions of \(\tau \). During the pulse, referred hereafter as in-pulse, the maximum alignment  monotonically rises for short pulses and saturates at \(\tau\gtrsim 0.2\)~ps (Fig.~\ref{fig:duration_duringpulse}, upper panel). Once the field lasts long enough to localize the pendular states, further lengthening of the pulse does not affect the peak of in-pulse alignment.
By contrast, the post-pulse alignment (Fig.~\ref{fig:duration_postpulse}, upper panel) depends strongly on \(\tau \) across the entire scanned range. Rapid oscillations appear at sub-picosecond durations, followed by broader modulations when \(\tau \) approaches or exceeds \(T_{\mathrm{rot}}\). At \(1\)~K, the short-pulse peak reaches nearly \(0.9\) near \(\tau\simeq 0.18\)~ps; at \(30\)~K, it drops to \(\approx 0.72\) and shifts to \(\tau\simeq 0.12\)--\(0.13\)~ps. Thermal averaging damps the fine oscillations without the main peaks vanishing.
Orientation exhibits an even stronger sensitivity to both temperature and pulse duration. In the short-pulse limit, the post-pulse orientation at \(20\)--\(30\)~K is heavily suppressed compared to \(1\)~K. At \(1\)~K, \(\vert{}\langle\cos\theta\rangle\vert{}_{\max}\) reaches \(\approx 0.6\) at intermediate durations rather than for impulsive excitation, and displays a second broad maximum at longer \(\tau \) (Fig.~\ref{fig:duration_postpulse}, lower panel). Similar nonmonotonic features appear in the in-pulse orientation (Fig.~\ref{fig:duration_duringpulse}, lower panel). 
\subsection{Time evolution and rotational populations} \label{sec:time_evolution}
\begin{figure}[t] \centering \includegraphics[width=\columnwidth]{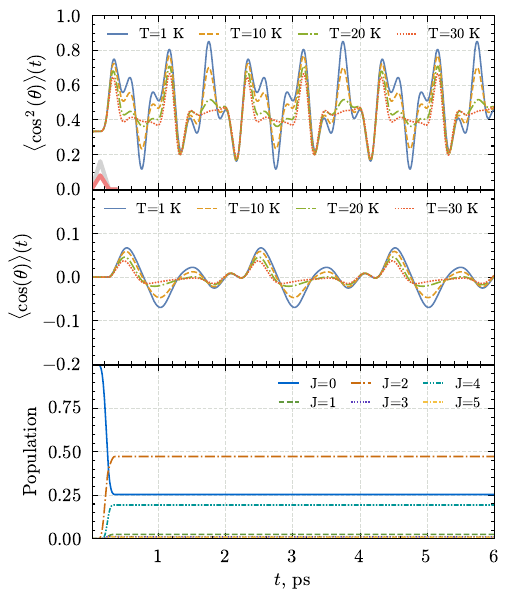} \caption{Time evolution for \(\tau=0.13\)~ps: alignment (top), signed orientation (middle), and zero-temperature rotational-state populations for \(J=0,\ldots,5\) (bottom). Solid, dashed, dash-dotted, and dotted curves correspond to \(T=1\), 10, 20, and 30~K, respectively. The shaded triangles indicate the scaled field envelopes.} \label{fig:time_0130} \end{figure}
\begin{figure}[t]
\centering
\includegraphics[width=\columnwidth]{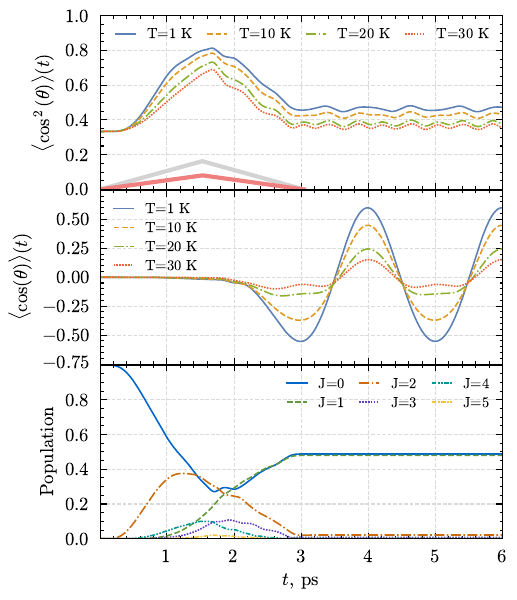}
\caption{Same as Fig.~\ref{fig:time_0130}, but for \(\tau=1.52\)~ps. The pulse spans \(0\leq t\leq 2\tau\) and peaks at \(t=\tau\).} \label{fig:time_1520} \end{figure}
\begin{figure}[t]
\centering
\includegraphics[width=\columnwidth]{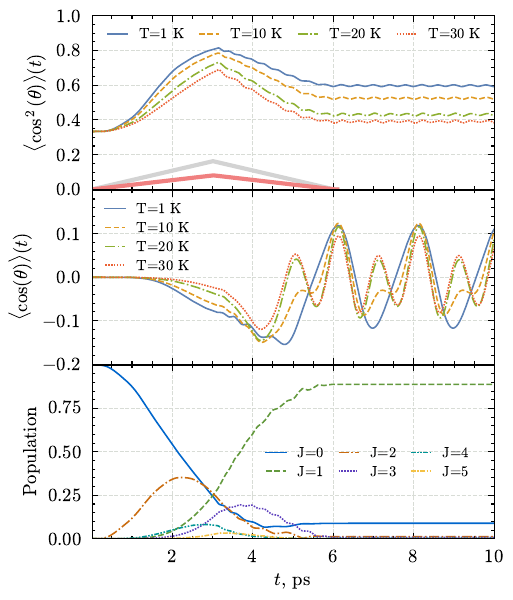}
\caption{Same as Fig.~\ref{fig:time_0130}, but for \(\tau=3.0\)~ps.} \label{fig:time_3000} \end{figure}
\begin{figure}[t]
\centering
\includegraphics[width=\columnwidth]{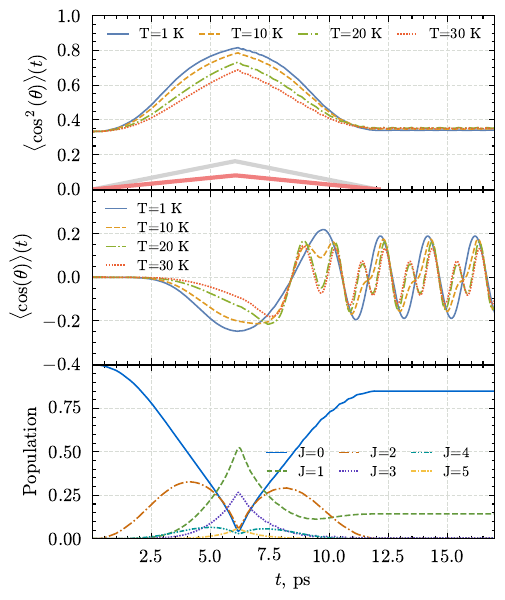}
\caption{Same as Fig.~\ref{fig:time_0130}, but for \(\tau=6.0\)~ps.} \label{fig:time_6000} \end{figure}
To trace the origin of these duration-dependent features, Figs.~\ref{fig:time_0130}--\ref{fig:time_6000} show the time-resolved observables and zero-temperature rotational populations \(\vert{}c_J(t)\vert{}^2\) for four representative durations. For \(\tau=0.13\)~ps (Fig.~\ref{fig:time_0130}), the pulse impulsively populates a broad superposition of states (\(J=0\) through \(5\)), generating sharp field-free alignment revivals and rapid orientation oscillations. Raising the temperature from \(1\) to \(30\)~K reduces the revival contrast due to phase averaging over thermally populated initial \((J,M)\) levels.
At the intermediate duration \(\tau=1.52\)~ps (Fig.~\ref{fig:time_1520}), the alignment follows the pulse envelope and decreases after turn-off, whereas the orientation exhibits large-amplitude post-pulse oscillations. For still longer pulses, the final rotational distribution becomes highly selective: at \(\tau=3.0\)~ps (Fig.~\ref{fig:time_3000}), nearly all population ends up in \(J=1\), whereas at \(\tau=6.0\)~ps (Fig.~\ref{fig:time_6000}), most of the population returns to \(J=0\) with a minor \(J=2\) admixture. Rather than monotonically climbing to higher \(J\), the population undergoes Rabi-like cycling among the lowest pendular levels during the linear rise and fall of the field.
This behavior can be captured in the two-state limit where only the lowest two rotational states remain populated after the pulse (\(t'=t-2\tau\geq 0\)):
\begin{equation}   \vert{}\Psi(t')\rangle=c_0\vert{}0,0\rangle+c_1e^{-2iBt'/\hbar}\vert{}1,0\rangle, \qquad \vert{}c_0\vert{}^2+\vert{}c_1\vert{}^2\simeq 1. \label{eq:long_pulse_superposition} \end{equation}
Because \(\cos\theta\) couples states with \(\Delta J=\pm 1\), the orientation oscillates at the \(J=0\leftrightarrow 1\) transition frequency, \begin{equation} \langle\cos\theta\rangle(t') =\frac{2}{\sqrt{3}}\operatorname{Re}\!\left[c_0^*c_1e^{-2iBt'/\hbar}\right], \label{eq:long_pulse_orientation} \end{equation}
with an amplitude bounded by \(1/\sqrt{3}\simeq 0.577\). In contrast, \(\cos^2\theta\) obeys the selection rule \(\Delta J=0,\pm 2\), so the cross term between \(J=0\) and \(J=1\) vanishes identically. The post-pulse alignment reduces to the static incoherent sum
\begin{align} \langle\cos^2\theta\rangle ={}&\vert{}c_0\vert{}^2\langle 0,0\vert{}\cos^2\theta\vert{}0,0\rangle +\vert{}c_1\vert{}^2\langle 1,0\vert{}\cos^2\theta\vert{}1,0\rangle \nonumber\\ ={}&\frac{1}{3}\vert{}c_0\vert{}^2+\frac{3}{5}\vert{}c_1\vert{}^2. \label{eq:long_pulse_alignment} \end{align}
When population is concentrated in \(J=1\) (as for \(\tau=3.0\)~ps in Fig.~\ref{fig:time_3000}), the residual alignment cannot exceed \(3/5=0.6\). As \(\tau \) increases further toward the adiabatic regime (\(\vert{}c_0\vert{}^2\to 1\), Fig.~\ref{fig:time_6000}), \(\langle\cos^2\theta\rangle\) approaches the isotropic value \(1/3\). Meanwhile, weak nonadiabatic transitions between \(J=0\) and \(J=1\) enhanced by the slope discontinuities at the start, peak, and end of the triangular envelope sustain the \(\Delta J=1\) coherence and keep the post-pulse orientation oscillating even when \(\Delta J=2\) alignment coherences are suppressed.
\subsection{Intensity dependence of a short triangular pulse} \label{sec:intensity}
\begin{figure}[t]
\centering
\includegraphics[width=\columnwidth]{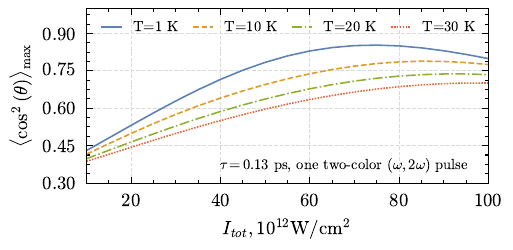}
\caption{Maximum post-pulse alignment for a two-color triangular pulse with \(\tau=0.13\)~ps as a function of total peak intensity \(I_{\mathrm{tot}}\). Solid, dashed, dash-dotted, and dotted curves correspond to \(T=1\), 10, 20, and 30~K, respectively.} \label{fig:intensity} \end{figure}
Figure~\ref{fig:intensity} shows the maximum post-pulse alignment as a function of \(I_{\mathrm{tot}}\) at \(\tau=0.13\)~ps. Across all four temperatures, \(\langle\cos^2\theta\rangle_{\max}\) grows monotonically with intensity and begins to saturate near the upper end of the range. At the highest intensities shown, the peak alignment exceeds \(0.8\) at \(1\)~K and remains above \(0.6\) at \(30\)~K.
\subsection{Relative-phase control of orientation} \label{sec:phase}
In the cycle-averaged potential of Eq.~(\ref{eq:effective_potential}), the polarizability term is independent of the relative phase \(\delta \), whereas the hyperpolarizability term scales as \(\cos\delta\). Shifting \(\delta\to\delta+\pi\) therefore inverts the sign of the orienting interaction without altering the aligning potential. Within this approximation, \(\delta=0\) and \(\delta=\pi\) yield opposite preferred orientation directions with identical peak magnitudes \(\vert{}\langle\cos\theta\rangle\vert{}_{\max}\). At \(\delta=\pi/2\) or \(3\pi/2\), the hyperpolarizability term vanishes and no net orientation is produced.
\section{Conclusion} \label{sec:conclusion}
We have analyzed the alignment and orientation of HBr driven by a single nonresonant two-color (\(\omega,2\omega\)) laser pulse with a triangular envelope. For fixed total intensity, the hyperpolarizability interaction is maximized at \(I_0^{(\omega)}/I_0^{(2\omega)}=2\). While the peak in-pulse alignment saturates for \(\tau\gtrsim 0.2\)~ps, the field-free alignment and orientation strongly depend on pulse duration with oscillatory nonmonotonic structure across both short and multi-picosecond pulse durations.
Time-dependent population analysis shows that varying \(\tau \) controls the composition of the post-pulse rotational wave packet: short pulses excite a broad superposition yielding strong alignment revivals, whereas longer pulses selectively populate the lowest rotational states (\(J=0,1\)), suppressing the maximum post-pulse alignment while preserving \(\Delta J=1\) orientation oscillations. Increasing the temperature from \(1\) to \(30\)~K reduces the revival amplitudes, most noticeably for orientation, without changing the qualitative duration and intensity influence. Together, the pulse duration and the relative harmonic phase provide an effective control over the rotational-state populations and the orientation direction.
\bibliography{koval}
\end{document}